\documentclass[10pt]{article}
\usepackage[a4paper,margin=0.75in]{geometry}
\usepackage{amsmath,amssymb}
\usepackage{graphicx}
\usepackage{booktabs}
\usepackage{multirow}
\usepackage{siunitx}
\usepackage{cite}
\usepackage{hyperref}
\usepackage{xcolor}
\usepackage{float}
\usepackage{authblk}
\usepackage[]{placeins}
\graphicspath{{paper_figures/}}
\usepackage{tikz}
\usetikzlibrary{fit,arrows.meta}
\title{\LARGE On Noise Robustness in Quantum Computational Sensing}

\author{
\begin{tabular}{c}
Satyam Pandey, Prabhat Anand, M. Girish Chandra\\
\textit{Tata Consultancy Services}\\
\textit{Bengaluru, India}\\
\texttt{satyam.dpandey@tcs.com}\\
\texttt{anand.prabhat@tcs.com}\\
\texttt{m.gchandra@tcs.com}
\end{tabular}
}

\date{}
\begin{document}
\maketitle
\begin{abstract}
Quantum Computational Sensing (QCS), which integrates quantum sensing (QS) with coherent quantum computation prior to measurement to achieve a Quantum Computational-Sensing Advantage (QCSA) over conventional sensing, has recently attracted attention~\cite{qcsPerspective2026}. A recent study has demonstrated considerable QCSA in classification tasks using Quantum Signal Processing (QSP) and Quantum Neural Networks (QNNs)~\cite{qcs2026}. However, these protocols have primarily been studied under idealized, noise-free dynamics, leaving the robustness of QCSA to realistic noise conditions and the potential benefits of noise-aware optimization largely unexplored. In this work, we investigate the robustness of single- and two-qubit QCS classifiers under noise models (depolarizing and thermal relaxation), alongside direct validation on IBM Quantum hardware under a fixed sensing-resource budget ($N = LS = 64$), where $L$ denotes the number of sensing layers and $S$ the number of measurement repetitions (shots). We further examine noise-aware training, wherever characterization of noise is possible, as a strategy to mitigate noise-induced performance degradation.
Our results reveal a depth noise trade off, where physical hardware noise shifts the optimal resource allocation for the two-qubit classifier from the maximum-depth configuration $(L,S)=(64,1)$ to the shallower $(32,2)$ configuration, while $(64,1)$ remains optimal for the single-qubit classifier. Noise simulations further reveal a shift toward $(16,4)$ at higher noise strengths. Importantly, the lowest classification errors obtained under the investigated noise conditions and on quantum hardware remain below the corresponding conventional-QS references at the same sensing-resource budget~\cite{qcs2026}. Noise-aware training further reduces performance degradation, while the preferred sensing-resource allocation changes with noise strength. Together, these results provide encouraging evidence that QCSA can persist under device noise, motivating further investigation using physical quantum sensors.
\end{abstract}
\section{Introduction}
\begin{figure*}[t]
 \centering
 \includegraphics[width=0.82\textwidth]{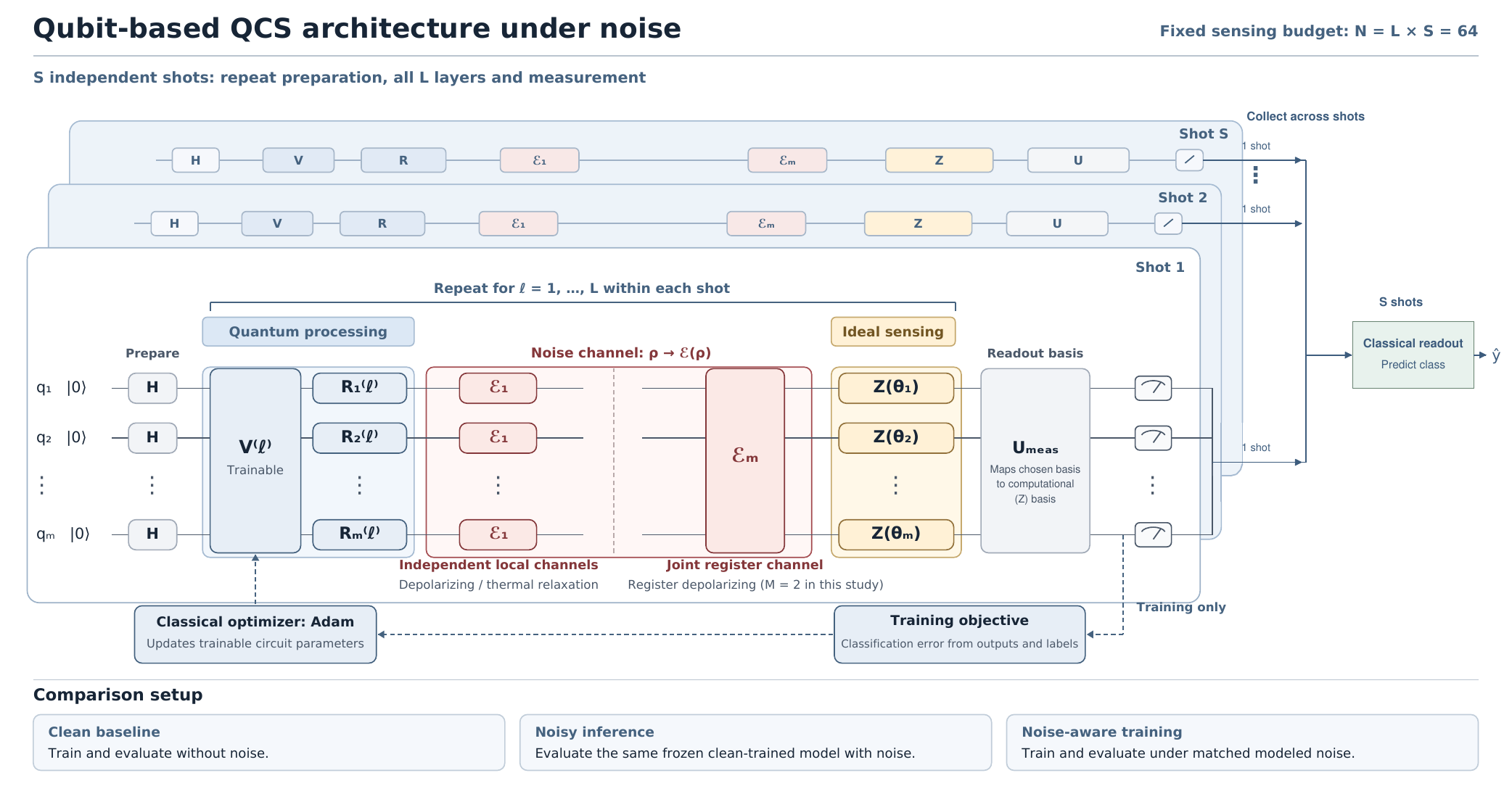}
\caption{Qubit-based QCS architecture and noise-comparison workflow. Each shot consists of state preparation, $L$ sensing layers, and measurement after a readout-basis rotation. The outcomes from $S$ independent circuit runs are combined for classification, with the sensing-resource budget fixed at $N=LS=64$. We compare a noise-free baseline, noisy inference with frozen clean-trained parameters, and noise-aware training using the same modeled channel and strength during training and evaluation. Classification performance is reported as finite-shot Bayes error for the single-qubit opt1DL task and finite-shot MLP classification error for the two-qubit Logspirals task.}
 \label{fig:workflow}
\end{figure*}

Quantum sensing (QS) exploits the interaction between a quantum system and an external signal to estimate physical parameters such as the amplitude, phase, or frequency of magnetic and electric fields, or mechanical displacement~\cite{degen2017}. In many sensing applications, however, an accurate estimate of the signal itself is not the final quantity of interest. Instead, the objective may be to evaluate a specific function of the signal, such as whether it exceeds a threshold or which class it belongs to. In conventional QS, the signal is first estimated from measurement data, and the target function is then evaluated through classical post-processing. Because measurement acts as an information bottleneck, errors in this intermediate estimate, which are fundamentally limited by shot noise, propagate into the final result~\cite{qcsPerspective2026}. Quantum computational sensing (QCS) offers an alternative by combining sensing with coherent quantum computation, so that the sensed information is processed before measurement and the readout directly approximates the target function~\cite{qcsPerspective2026}. By bypassing the intermediate signal-reconstruction step, QCS can achieve higher task accuracy for a fixed sensing-resource budget or require fewer resources to achieve a specified accuracy~\cite{qcsPerspective2026}. This improvement is referred to as Quantum Computational-Sensing Advantage (QCSA). For a given inference task and sensing-resource budget $N$, QCSA is identified when the classification error achieved by QCS is lower than that of the corresponding optimal conventional-QS strategy~\cite{qcs2026}. In the present work, we assess this advantage by comparing the classification errors obtained under noise against conventional-QS references at the same sensing-resource budget, taken from Ref.~\cite{qcs2026}.
QCS and closely related quantum-computation-enhanced sensing approaches have been investigated across a broad range of tasks and architectures, including quantum sensor networks for estimating functions of multiple parameters, bosonic and single-qubit quantum signal processing (QSP)~\cite{low2017,martyn2021}, quantum neural networks (QNNs) for classification of spatiotemporal signals and quantum-search-based sensing~\cite{qcsPerspective2026}. In particular, quantum search sensing has shown how quantum computation can provide a sensing advantage by combining Grover-type search with QSP to detect weak oscillating signals over an unknown frequency range~\cite{allen2025}. QCS has also been experimentally investigated for classification using superconducting-qubit platforms~\cite{qcsPerspective2026}.
Of particular relevance to the present work are QCS protocols based on QSP and QNN. In these protocols, signal-dependent sensing operations are alternated with trainable quantum operations and quantum processing of the sensed signal is performed before measurement~\cite{qcs2026,qcsPerspective2026}. Following Ref.~\cite{qcs2026}, the sensing resource is quantified by the total number of sensing periods $N$. If $L$ layers of sensing operations are performed coherently before each measurement and the complete protocol is repeated for $S$ shots, the total sensing-resource budget is
\begin{equation}
N = L S .
\label{eq:budget}
\end{equation}
Thus, for a fixed $N$, increasing the depth $L$ necessarily decreases the number of available shots $S$, which introduces a trade-off between circuit depth and shots available. Increasing $L$ increases the complexity of the nonlinear transformation that can be applied to the sensed signal~\cite{qcs2026}. However, additional quantum processing also increases circuit depth and therefore the opportunity for hardware noise and decoherence to accumulate.
Ref.~\cite{qcs2026} considered single-qubit and multi-qubit classification problems in which the target class is a highly nonlinear function of the sensed phase. Under ideal quantum evolution, these protocols were shown to achieve lower classification error than corresponding conventional-QS strategies at matched sensing resources~\cite{qcs2026}. However, whether the QCSA persists under realistic noise remains an important question~\cite{qcsPerspective2026}. The central objective of this work is therefore to examine whether QCSA can remain observable when QCS protocols are subjected to noise, rather than only under ideal quantum evolution. We investigate how noise affects the allocation of sensing resources between circuit depth and shots, whether noise-aware optimization can mitigate the resulting degradation, and whether the advantage remains evident during execution on quantum hardware. The present work investigates this problem by introducing noise mechanisms (depolarizing and thermal relaxation) into both single- and two-qubit QCS classifiers and comparing the inference of noise-free trained classifiers under noise with noise-aware retraining. The complete analysis workflow is summarized in Fig.~\ref{fig:workflow}. We address four questions: 1) How rapidly does QCS classification performance degrade as noise strength increases? 2) Does the optimal allocation of a fixed sensing-resource budget between sensing depth and shots change under noise? 3) Do the simulated trends carry over to execution of frozen, noise-free trained models on a physical quantum hardware? 4) Can matched noise-aware training recover classification performance lost during noisy inference? Local depolarizing noise and thermal relaxation are considered for both architectures, while an additional two-qubit depolarizing channel is studied for the two-qubit architecture.
\section{Methods}
\subsection{Quantum computational sensing}
We consider the QCS architecture introduced in Ref.~\cite{qcs2026}. The overall QCS unitary is written as~\cite{qcs2026}
\begin{equation}
U_{\mathrm{QCS}} = U_{\mathrm{meas}} \left[ \prod_{\ell=1}^{L} U_{\mathrm{sense}}\!\left(u^{(\ell)}\right) U_{\mathrm{coh}}^{(\ell)} \right],
\label{eq:qcs}
\end{equation}
where $U_{\mathrm{sense}}(u^{(\ell)})$ describes the physical interaction between the quantum sensor and the signal $u^{(\ell)}$ during sensing layer $\ell$, $U_{\mathrm{coh}}^{(\ell)}$ denotes the trainable quantum operation, and $U_{\mathrm{meas}}$ prepares the final measurement basis. For a static signal, as considered in the classification tasks studied here, $u^{(\ell)}=u$ for all layers. In the present work, the sensing-resource budget is fixed at $N=64$ for all experiments. For the single-qubit QSP-based binary-classification task, we consider four allocations, $(L,S)\in \{(8,8),(16,4),(32,2),(64,1)\}$, all satisfying $LS=64$. For the two-qubit QNN-based classification task, we additionally include shallower configurations with more shots, $(L,S)\in \{(1,64),(4,16),(8,8),(16,4),(32,2),(64,1)\}$. These allocations span the regime from shallow circuits with many shots to deep circuits approaching the single-shot limit.
\subsection{Evaluation methodology}
To separate degradation caused by noise from improvements obtained through noise-aware optimization, and to test performance in physical devices, four evaluation regimes are considered. 1) Noise-free baseline: Models are trained and evaluated under ideal, noise-free evolution. These results establish the baseline QCS performance for each sensing-resource allocation. 2) Noisy inference: Parameters obtained from noise-free training are kept fixed, while the trained model is evaluated with a specified noise channel applied during the quantum processing stage. This isolates degradation caused by noise without allowing the model to adapt to it. 3) Evaluation on hardware: Noise-free trained parameters are frozen and executed in Qiskit, first with Aer noise derived from the selected IBM backend (\texttt{ibm\_aachen}) and then on the physical processor itself, with no training or fine-tuning on the device (Sec.~\ref{sec:hardware_validation}). 4) Noise-aware training (NAT): The same noise channel used during evaluation is incorporated into training. This assumes that the noise can be characterized and represented by a suitable noise channel, allowing model parameters to be optimized using this information. Even when the noise cannot be fully characterized, incorporating partial knowledge of the noise may still improve performance.
\subsection{Noise models}
Noise is introduced only during the quantum processing stage, after each trainable layer, while signal-sensing operations are assumed ideal. All noise channels are implemented using the standard noise models available in Qiskit Aer~\cite{qiskitAerNoise}. Four noise models are used:
\begin{enumerate}
\item \emph{Local depolarizing noise} acts independently on each qubit after every coherent-processing layer. With probability $p$ the qubit state is replaced by the maximally mixed state, $\rho\rightarrow(1-p)\rho+p\,I/2$~\cite{qiskitDepol}, so larger $p$ corresponds to stronger loss of information. It is a phenomenological model of gate error and is used to qualitatively study the effect of the noise on performance. Six non-zero strengths are investigated: $p\in\{10^{-4},5\times10^{-4},10^{-3},2\times10^{-3},5\times10^{-3},10^{-2}\}.$
\item \emph{Thermal relaxation} is the physical decoherence of a qubit~\cite{garner2025}. It is characterized by the longitudinal relaxation time $T_1$ (energy relaxation) and the transverse relaxation time $T_2$ (decoherence), with $T_2/T_1=0.8$ throughout, which satisfies the physical requirement $T_2\le 2T_1$. The excited-state population at equilibrium is set to zero in the Qiskit Aer implementation~\cite{qiskitAerNoise}. The noise strength is parameterized by the dimensionless operation duration $\tau_g/T_1$, where $\tau_g$ is the effective duration of one noisy quantum operation, and the explored values follow the same grid as local depolarizing.
\item \emph{Register depolarization}, considered only for the two-qubit architecture, is the same depolarizing channel applied jointly to the complete two-qubit register, $\rho\rightarrow(1-p_2)\rho+p_2\,I/4$, and is parameterized by $p_2$~\cite{qiskitDepol}. Like local depolarization, it is a phenomenological model. Equal numerical values of $p$, $p_2$, and $\tau_g/T_1$ should not be interpreted as equal accumulated circuit infidelity: the channels are physically different, and total degradation additionally depends on circuit depth and on the number and location of channel applications.
\item \emph{Backend-derived noise} is the only model that corresponds to a real device. For the hardware validation of Sec.~\ref{sec:hardware_validation}, the complete noise model of the selected IBM backend (ibm\_aachen) was generated by Qiskit~\cite{qiskitAerNoise}. It approximates the errors of that device, its error rates are set by the device and are not tunable, and it serves as an intermediate benchmark between the controlled channels and the physical processor.
\end{enumerate}

\subsection{Tasks and classification metrics}
Following Ref.~\cite{qcs2026}, we use the binary nonlinear-classification task referred to there as opt1DL for the single-qubit experiments and the Logspirals task for the two-qubit experiments. For the single-qubit task, the circuit is run $S$ times, and each shot returns 0 or 1. Let $Y$ be the count, the number of the $S$ shots that returned 1. The class is decided from $Y$ using the Bayes-optimal rule~\cite{devroye}: each count is assigned to the class with the larger posterior probability, and the resulting average probability of misclassification is the Bayes classification error. For the two-qubit task, the frequencies of the four computational-basis outcomes over the $S$ shots are supplied to a small trained multilayer perceptron (MLP), and performance is reported as the MLP classification error~\cite{qcs2026}. Here $N$ counts sensing periods per qubit, following~\cite{qcs2026}. Conventional-QS reference errors at $N=64$ are taken from~\cite{qcs2026} for the single-qubit task ($\approx 41\%$). For the two-qubit task, we evaluated the conventional-QS baseline at the same budget with the code released with~\cite{qcs2026}, obtaining approx. $29.8\%$.

\subsection{Training and hyperparameter selection}
All models are trained with the Adam optimizer~\cite{kingma2014} for 250 epochs using cross-entropy loss. Each resource allocation pair is trained for 20 independent random initializations, and every candidate hyperparameter setting is trained with the same 20 random seeds, so that all settings start from identical initializations. For all the allocations of the noise-free models, to reduce the initialization sensitivity, the learning rate and batch size were optimized through a grid search, choosing the setting with the smallest standard deviation of the final error across the 20 runs, among the settings whose mean final error was comparable to the lowest mean (Appendix~\ref{app:hparams}). Reported values are the mean $\pm$ sample standard deviation (SD) over the 20 initializations.
\section{Results}
\subsection{Noise-free performance and resource-allocation dependence}
\begin{figure*}[t]
 \centering
 \includegraphics[width=0.82\textwidth]{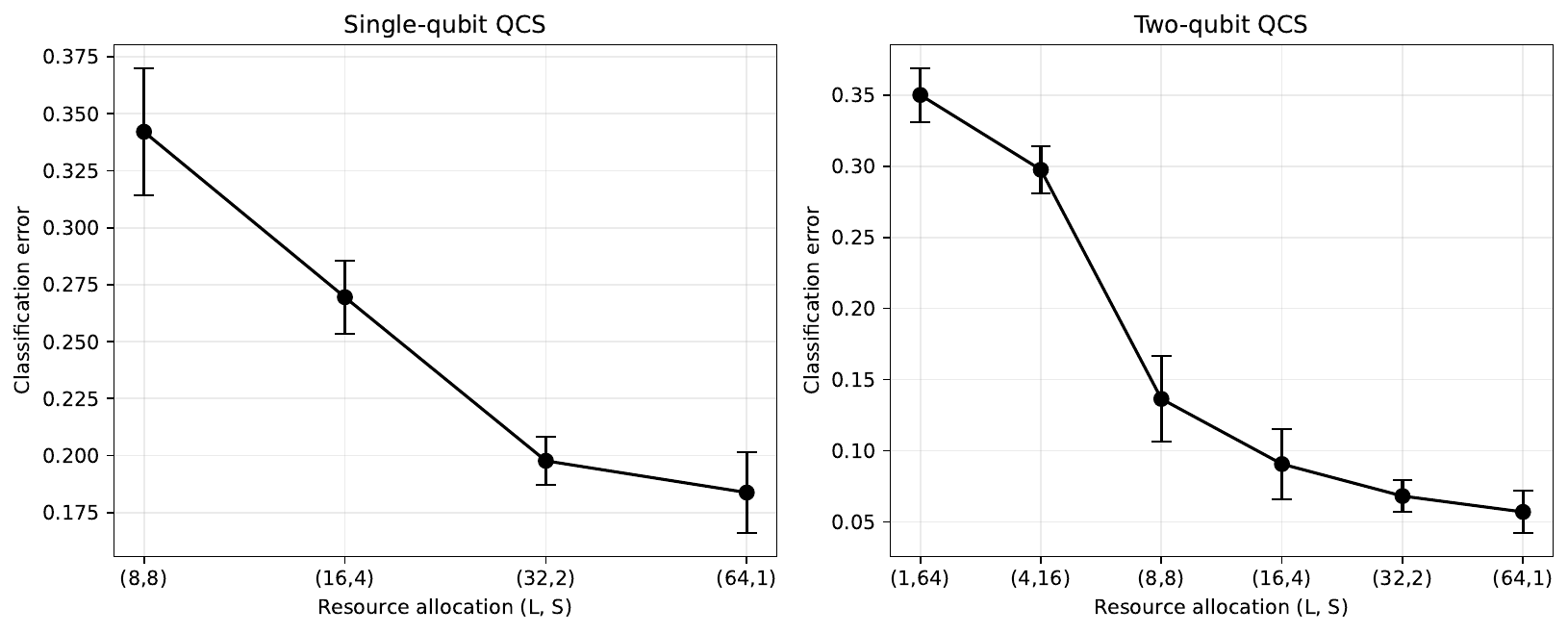}
 \caption{Noise-free classification error as a function of sensing-resource allocation $(L,S)$ at $N=64$. Markers show the mean and error bars the standard deviation over 20 random initializations. The panels illustrate allocation dependence within each task rather than a direct comparison of absolute performance between architectures.}
 \label{fig:clean}
\end{figure*}

We first investigate how sensing-resource allocation affects QCS classification performance in the absence of noise. This establishes a reference for understanding whether deeper circuits or additional shots are more beneficial before introducing hardware imperfections. Table~\ref{tab:clean} summarizes the resulting classification errors, while Fig.~\ref{fig:clean} shows their dependence on resource allocation.

\begin{table*}[t]
 \centering
 \caption{Noise-free classification performance at fixed sensing-resource budget $N=64$. 1Q and 2Q denote the single- and two-qubit tasks. Values are the mean $\pm$ standard deviation (SD) over 20 random initializations, using the hyperparameters in Table~\ref{tab:hparams}.}
 \label{tab:clean}
 \begin{tabular}{lcc}
 \toprule
 System & $(L,S)$ & Mean error $\pm$ SD \\
 \midrule
 1Q Bayes & $(8,8)$ & $0.3421 \pm 0.0280$ \\
 1Q Bayes & $(16,4)$ & $0.270 \pm 0.016$ \\
 1Q Bayes & $(32,2)$ & $0.1977 \pm 0.0107$ \\
 1Q Bayes & $\mathbf{(64,1)}$ & $\mathbf{0.1838 \pm 0.0179}$ \\
 \midrule
 2Q MLP & $(1,64)$ & $0.3500 \pm 0.0189$ \\
 2Q MLP & $(4,16)$ & $0.2975 \pm 0.0163$ \\
 2Q MLP & $(8,8)$ & $0.1365 \pm 0.0301$ \\
 2Q MLP & $(16,4)$ & $0.0907 \pm 0.0248$ \\
 2Q MLP & $(32,2)$ & $0.0682 \pm 0.0111$ \\
 2Q MLP & $\mathbf{(64,1)}$ & $\mathbf{0.0571 \pm 0.0150}$ \\
 \bottomrule
 \end{tabular}
\end{table*}

As we can see in Fig.~\ref{fig:clean} the error decreases with circuit depth for both tasks, and $(L,S)=(64,1)$ gives the lowest mean error in both cases, showing that for a fixed budget it is better to spend sensing resources on a deeper circuit than on more shots. The gains saturate at large $L$: for both tasks the means of $(32,2)$ and $(64,1)$ differ by only about one percentage point, which is comparable to the standard deviation across initializations, so these two allocations are comparable and the ranking between them is not conclusive. For the two-qubit task the largest improvement occurs between $(4,16)$ and $(8,8)$, where the error drops by about $16$ pp, compared with about $5$ pp or less at every other step. A plausible explanation is that very shallow circuits have too few sensing layers to capture the nonlinear structure of the Logspirals task. Although shallower circuits allow more shots under a fixed sensing-resource budget, sufficient circuit depth is needed to achieve the expressivity required to make effective use of those additional shots.
As indicated by the error bars, training performance varies substantially across initializations for several allocations. Before hyperparameter tuning, some initializations of the deepest two-qubit allocation failed to train and remained near chance level. Tuning eliminated these failures, but a spread of one to a few percentage points remains across allocations and should be considered when comparing neighbouring allocations. This sensitivity to initialization suggests a potentially complex optimization landscape in which different starting points can lead to different training outcomes.
\subsection{Noise robustness and resource allocation}
\subsubsection{Single-qubit results}
\label{sec:oneq_noise}
Having established the noiseless baseline, we next investigate whether the advantage of deeper circuits persists when noise accumulates during circuit execution. We examine whether noise changes the preferred sensing-resource allocation and whether noise-aware training can recover the resulting performance loss. For the single-qubit opt1DL task, we compare noisy inference with matched noise-aware training under the local depolarizing and thermal-relaxation models described in Methods. 

\begin{figure*}[ht]
 \centering
 \includegraphics[width=0.95\textwidth]{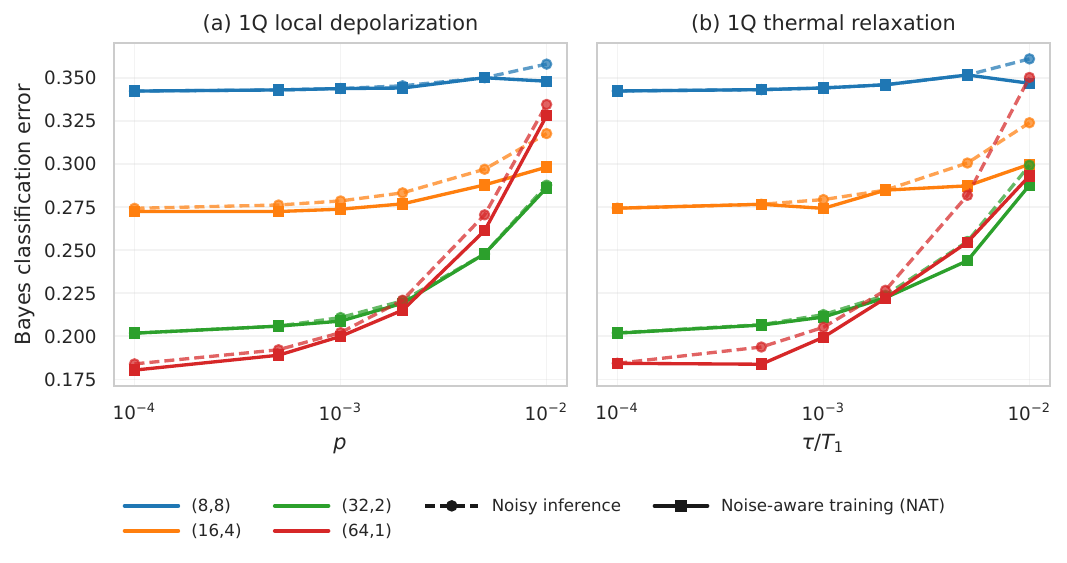}
 \caption{Single-qubit finite-shot Bayes classification error at $N=64$ for each allocation $(L,S)$ as a function of (a) the local depolarizing probability $p$ and (b) the thermal-relaxation strength $\tau_g/T_1$. Dashed curves show noisy inference using noise-free-trained parameters, whereas solid curves show models trained and evaluated under the corresponding noise condition (noise-aware training, NAT). Each point is the mean over 20 initializations; where the NAT mean was above the inference mean because of run-to-run variance, it is capped at the inference value.}
 \label{fig:oneq}
\end{figure*}

Figure~\ref{fig:oneq} shows the resulting finite-shot Bayes classification errors.
Noise degrades deeper circuits more strongly, because they undergo more noisy processing steps, so the optimal allocation shifts away from the noise-free optimum $(64,1)$. Under noisy inference, $(64,1)$ remains the lowest-error allocation only at weak noise, and $(32,2)$ becomes the best from $p,\tau_g/T_1=2\times10^{-3}$ onward. For NAT this shift occurs later, between $2\times10^{-3}$ and $5\times10^{-3}$. At the strongest noise, $10^{-2}$, the error of $(64,1)$ increases by about $15$--$17$ percentage points (pp), compared with under $2$ pp for $(8,8)$, and under noisy inference it is overtaken by $(16,4)$. Thermal relaxation degrades every allocation more than local depolarization at the same numerical parameter value.
Noise-aware training recovers part of this loss. Its benefit is largest for the deepest circuit under thermal relaxation, where it reduces the $(64,1)$ error by about $6$ pp and brings it close to that of $(32,2)$, and it is modest elsewhere. At some weak-noise points the NAT mean is slightly above the inference mean. These differences are smaller than the spread across initializations and are attributed to run-to-run variance, and they are capped at the inference value in Fig.~\ref{fig:oneq}.
For the same single-qubit nonlinear-classification task and sensing-resource budget $N=64$, Ref.~\cite{qcs2026} reports a conventional-QS classification error of approximately $0.41$.
Every allocation stays below this reference in all the investigated conditions shown in Fig.~\ref{fig:oneq}, and the best allocation remains about $11$--$12$ pp below it at the strongest noise. Within the assumptions of the simulated noise models, QCSA therefore persists throughout the explored single-qubit noise regime.
\subsubsection{Two-qubit results}
\label{sec:twoq_noise}
\begin{figure*}[ht]
 \centering
 \includegraphics[width=0.95\textwidth]{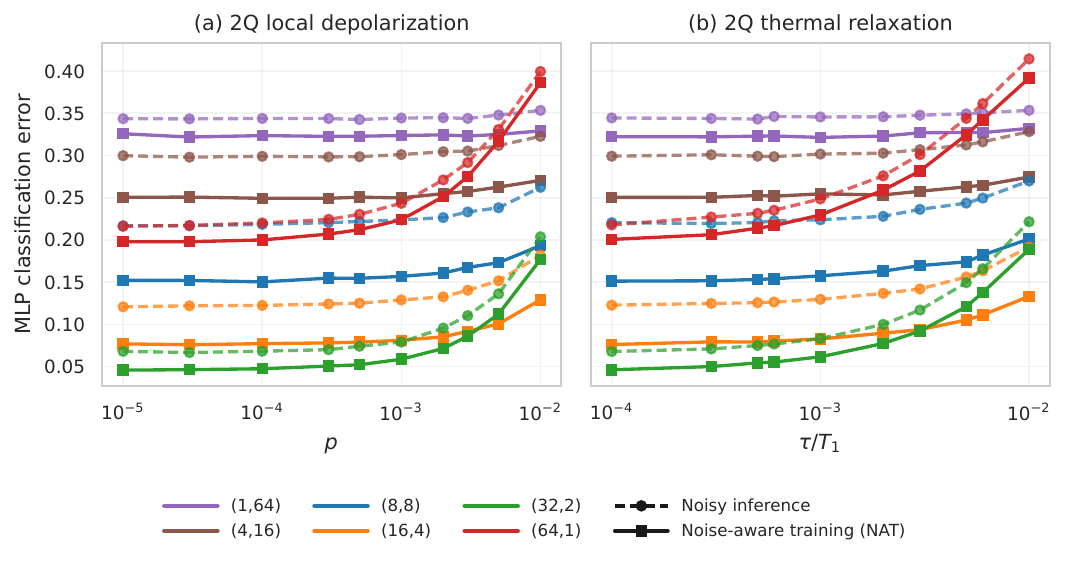}
 \caption{Two-qubit finite-shot MLP classification error at $N=64$ for each allocation $(L,S)$ as a function of (a) the local depolarizing probability $p$ and (b) the thermal-relaxation strength $\tau_g/T_1$. Results compare noisy inference using noise-free-trained models with matched noise-aware training (NAT).}
 \label{fig:twoq}
\end{figure*}

We next extend the analysis to the two-qubit QNN classifier to examine how the depth noise trade-off evolves with circuit width. Unlike the single-qubit architecture, the two-qubit circuit includes entangling operations, which make the circuit more complex and allow noise to act jointly on the register. Using the same local depolarizing and thermal-relaxation models, we compare noisy inference with matched noise-aware training for the Logspirals task. Figure~\ref{fig:twoq} presents the resulting finite-shot MLP classification errors.

\begin{figure}[ht]
 \centering
 \includegraphics[width=0.6\textwidth]{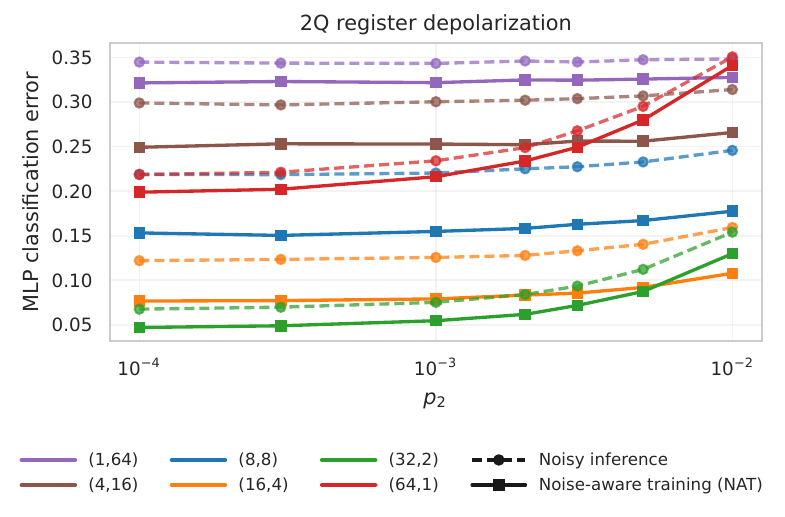}
 \caption{Two-qubit finite-shot MLP classification error at $N=64$ for each allocation $(L,S)$ as a function of the register-depolarization probability $p_2$, comparing noisy inference using noise-free-trained models with matched noise-aware training (NAT).}
 \label{fig:register}
\end{figure}

At low and moderate noise, Fig.~\ref{fig:twoq} shows that $(32,2)$ remains the lowest-error allocation, while stronger noise changes the optimal resource allocation. Under local depolarization, $(32,2)$ remains optimal for noisy inference through $p=5\times10^{-3}$, whereas at $p=10^{-2}$ the minimum error is obtained with $(16,4)$. For noise-aware training, this change occurs earlier, with $(16,4)$ becoming optimal at $p=5\times10^{-3}$.
A similar change can be observed under thermal relaxation. Noise-aware training favors $(16,4)$ from approximately $\tau_g/T_1=5\times10^{-3}$, while noisy inference shifts to $(16,4)$ only at a higher strength. The allocation that is best at low noise therefore need not remain optimal once the accumulated cost of deeper noisy processing becomes sufficiently large, and noise-aware training moves the optimum toward shallower circuits sooner than inference does. 
While the preceding experiments consider noise acting independently on individual qubits, they do not capture the effect of a channel acting jointly on the complete register. We therefore investigate two-qubit register depolarization to examine whether the resource-allocation trends and benefits of noise-aware training persist under a joint noise model. Figure~\ref{fig:register} compares noisy inference with matched noise-aware training.

Under noisy inference, Fig.~\ref{fig:register} shows that $(32,2)$ remains optimal through $p_2=10^{-2}$, whereas noise-aware training favors $(16,4)$ at this strength. For $(16,4)$, the noise-aware-trained error ends approximately $1.4$ pp below the noise-free error of the same models. This should not be read as noise improving the classifier: a likely reason is that the noise-free model was not at the best solution for this allocation, and retraining found a better one.
\begin{table*}[t]
 \centering
 \caption{Best observed two-qubit performance at the strongest investigated noise strength, $10^{-2}$. NAT gain is the noisy-inference error minus the NAT error, both evaluated at the best NAT allocation $(16,4)$. NAT--noise-free is the NAT error minus the noise-free error of the checkpoint used for noisy inference at that allocation. This checkpoint baseline is distinct from the retuned baseline in Table~\ref{tab:clean}.}
 \label{tab:strong}
 \begin{tabular}{lcccccc}
 \toprule
 Noise & Best inference & Error & Best NAT & Error & NAT gain & NAT--noise-free \\
 \midrule
 Local depolarizing & $(16,4)$ & $18.20\%$ & $(16,4)$ & $12.92\%$ & $5.28$ pp & $+0.72$ pp \\
 Thermal relaxation & $(16,4)$ & $19.18\%$ & $(16,4)$ & $13.32\%$ & $5.86$ pp & $+1.12$ pp \\
 Register depolarizing & $(32,2)$ & $15.40\%$ & $(16,4)$ & $10.79\%$ & $5.13$ pp & $-1.41$ pp \\
 \bottomrule
 \end{tabular}
\end{table*}
Table~\ref{tab:strong} summarizes the strongest investigated two-qubit noise conditions and the corresponding best-performing allocations. At the strongest noise, $(16,4)$ is the best allocation for noise-aware training under all three channels, and it is also best for noisy inference under local depolarization and thermal relaxation. At matched allocation $(16,4)$, NAT lowers the noisy-inference error by about $5$--$6$ pp across the three channels and finishes within about $1.5$ pp of the corresponding noise-free checkpoint baseline (Table~\ref{tab:strong}). At the strongest noise, the errors in Table~\ref{tab:strong} remain below the two-qubit conventional-QS reference of approximately $29.8\%$ at $N=64$.

\subsection{Backend-Derived Noise Simulation and IBM Quantum Hardware Validation}
\label{sec:hardware_validation}

\begin{figure*}[t]
\centering
\includegraphics[width=0.48\linewidth]{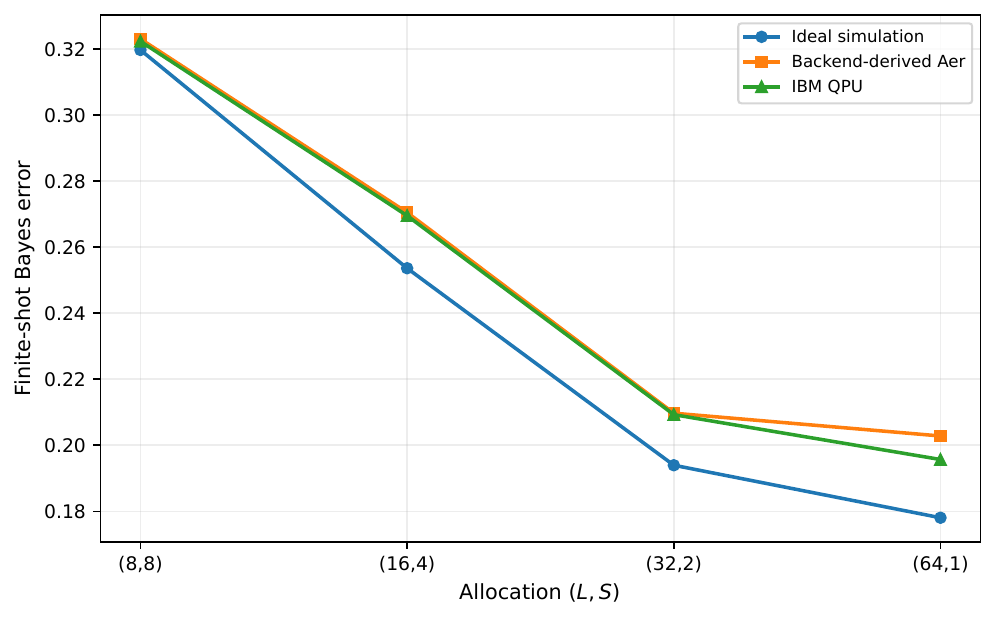}\hfill
\includegraphics[width=0.48\linewidth]{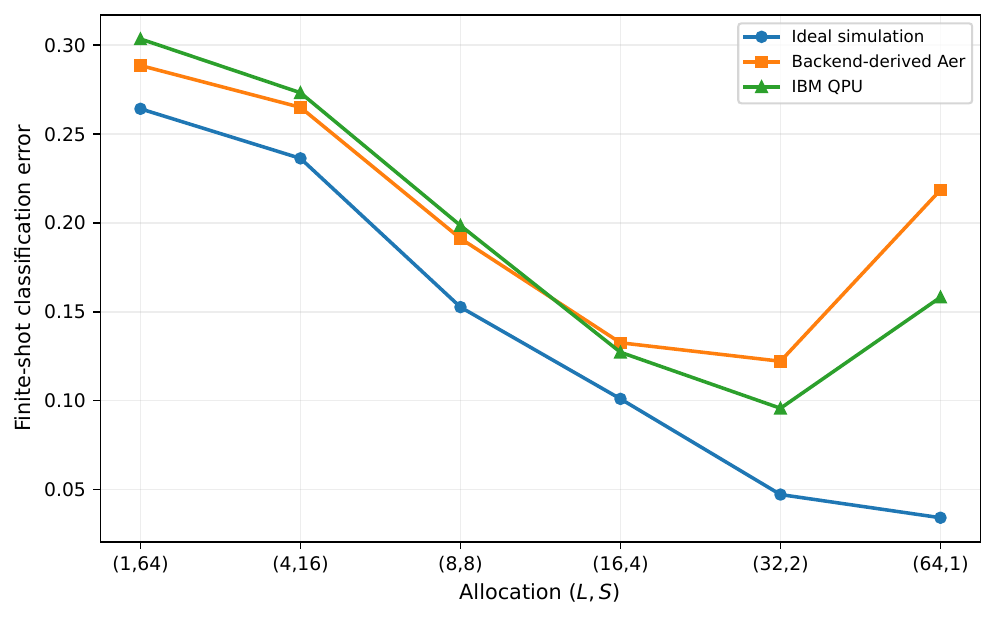}
\caption{Finite-shot error for each allocation $(L,S)$ at fixed budget $LS=64$ under ideal simulation, backend-derived Aer simulation, and quantum hardware execution, with the same frozen model and sensing allocation in all three environments. (a) Single-qubit Bayes error. (b) Two-qubit classification error on a balanced 100-example subset.}
\label{fig:hardware}
\end{figure*}

While controlled noise simulations allow us to isolate the effects of individual noise mechanisms, real quantum processors experience multiple sources of error simultaneously. We therefore investigate whether the depth noise trade-offs observed in simulation also appear under realistic device conditions and whether QCSA persists during physical hardware execution. To examine this, we evaluated the best models trained under noiseless conditions for each of the resource allocation and task in Qiskit~\cite{qiskit2024} under two conditions: Qiskit Aer simulation using a model derived from the calibration of the IBM backend \texttt{ibm\_aachen}~\cite{qiskitAerNoise} and its corresponding real quantum hardware. All parameters were frozen, so no training was performed on hardware. Each circuit repeats the signal rotation at every logical sensing layer, interleaved with the learned control operations. Compiling such a circuit for hardware creates a problem: the transpiler can merge adjacent operations~\cite{qiskit2024}, and without barriers a fixed single-qubit circuit collapses to a single rotation, so the structure of $L$ sequential sensing layers is lost. To prevent this, barriers were inserted between layers so that transpilation cannot merge operations across them, and the layer structure is preserved in the executed circuit. Signal rotations were implemented as classically specified gates, so this validates execution of the interleaved QCS circuit under device noise rather than sensing of an external field. Circuits were run with Qiskit Runtime \texttt{SamplerV2} (4096 shots per input, transpilation optimization level~1), and the measured outcome distribution was resampled with the allocation-specific $S$ so that $N=LS=64$ is preserved. The results are summarized in Fig.~\ref{fig:hardware}.
\subsubsection{Single-qubit results}
\begin{table}[!hbtp]
\centering
\caption{Single-qubit finite-shot Bayes error at fixed budget $LS=64$ under ideal simulation, backend-derived Aer simulation, and quantum hardware execution. }
\label{tab:oneq_hardware}
\begin{tabular}{ccrrrr}
\toprule
$L$ & $S$ & Ideal & Aer & Hardware & Depth\\
\midrule
8 & 8 & 0.319768 & 0.323113 & 0.322404 & 47\\
16 & 4 & 0.253647 & 0.270537 & 0.269564 & 87\\
32 & 2 & 0.193968 & 0.209735 & 0.209294 & 167\\
64 & 1 & \textbf{0.178065} & \textbf{0.202830} & \textbf{0.195703} & 327\\
\bottomrule
\end{tabular}
\end{table}
The allocation ranking observed in noise-free simulation is preserved on hardware, with $(64,1)$ best, and the hardware penalty stays below $2$ pp for every allocation (Table~\ref{tab:oneq_hardware}, Fig.~\ref{fig:hardware}(a)), even though the layer structure is retained and the deepest circuit has depth 327. A likely reason is that the single-qubit circuit runs on one physical qubit and uses only single-qubit gates, which are the most accurate operations on the device and need no entangling gates or inter-qubit routing.
The Aer simulation closely tracks the hardware result, which is marginally better in every case, so the calibration-derived simulation is slightly conservative. All hardware errors lie below the conventional QS reference of approximately $0.41$~\cite{qcs2026}.
\subsubsection{Two-qubit results}
Unlike the single-qubit circuits, the two-qubit circuits run on a coupled pair of qubits and require entangling gates, and the pair cannot be chosen freely for the best individual qubits.
The transpiled circuits retain their depth, which grows from 57 to 1128 as $L$ increases (Table~\ref{tab:twoq_hardware}).
\begin{table}[!htbp]
\centering
\caption{Two-qubit finite-shot classification error under ideal simulation, backend-derived Aer simulation, and quantum hardware execution, with transpiled circuit depth.}
\label{tab:twoq_hardware}
\begin{tabular}{ccrrrr}
\toprule
$L$ & $S$ & Ideal & Aer & Hardware & Depth\\
\midrule
1 & 64 & 0.26410 & 0.28846 & 0.30339 & 57\\
4 & 16 & 0.23623 & 0.26492 & 0.27312 & 108\\
8 & 8 & 0.15259 & 0.19118 & 0.19847 & 176\\
16 & 4 & 0.10099 & 0.13254 & 0.12720 & 312\\
32 & 2 & 0.04719 & \textbf{0.12215} & \textbf{0.09571} & 584\\
64 & 1 & \textbf{0.03416} & 0.21850 & 0.15816 & 1128\\
\bottomrule
\end{tabular}
\end{table}
In ideal simulation the error falls steadily with depth, and $(64,1)$ is best. On hardware this trend reverses at the deepest allocation: $(32,2)$ gives the lowest hardware error, whereas the error of $(64,1)$ rises by $12.4$ pp, compared with $4.9$ pp for $(32,2)$ (Table~\ref{tab:twoq_hardware}, Fig.~\ref{fig:hardware}(b)). The hardware penalty is much larger than for a single qubit and grows with depth beyond $(32,2)$. Backend-derived Aer shows the same reversal, so the ideal-optimal allocation does not remain optimal once the depth-1128 circuit of $(64,1)$ is executed under device noise. Aer is conservative for the three deepest allocations, where the hardware error is lower than the Aer error, and slightly optimistic for $L\leq 8$. The hardware errors of $(32,2)$ and $(16,4)$ differ by about one standard deviation on this 100-example subset, so their relative ranking is not conclusive, whereas the degradation of $(64,1)$ is clear. The best hardware error, $0.0957$ at $(32,2)$, is well below the conventional-QS reference of approximately $0.298$ at $N=64$. The shallowest allocation, $(1,64)$, reaches $0.3034$ on hardware, comparable to this reference, and therefore shows no advantage.

\section{Discussion and limitations}
The results highlight a fundamental trade-off between the expressivity gained through deeper circuits and the accumulation of noise during circuit execution. At a fixed sensing-resource budget, increasing circuit depth also reduces the number of available shots. Consequently, the allocation that performs best under ideal evolution need not remain optimal under noise. This suggests that practical QCS implementations should optimize circuit depth and shots jointly, taking into account the noise characteristics of the target device. The backend-derived simulations capture the main hardware trends but do not reproduce every quantitative difference, highlighting the need for experimentally calibrated noise models.
Noise-aware training recovers part of the loss when the noise can be modelled, supporting the optimization of QCS processing under hardware imperfections. The benefit of noise-aware training depends on the channel and allocation. For the single-qubit task, the largest observed gain occurs for the deepest circuit under thermal relaxation. For the two-qubit task, gains occur under both depolarizing and thermal relaxation models at the strongest investigated noise. The sensitivity of deep circuits to initialization, which tuning of the learning rate and batch size reduced, is a further reason to treat results for deep allocations as dependent on training quality. The lowest-error configurations, including the best hardware result, remain below the conventional-QS references at $N=64$~\cite{qcs2026}, whereas the shallowest two-qubit allocation on hardware is comparable to the reference, so noise does not immediately eliminate the computational sensing advantage.
The study has several limitations. Apart from the inference-only hardware validation, the experiments are simulations with hardware-motivated effective noise models that apply noise only after the processing layers and omit state-preparation and measurement errors, crosstalk, drift, and noise during sensing, so they characterize qualitative trends rather than a specific device. Only one budget, $N=64$, and one task per qubit count were studied, so the single- and two-qubit errors cannot be compared directly. The two-qubit noise experiments use previously trained checkpoint models that were not retuned (Table~\ref{tab:hparams}), and noise-aware training reuses the noise-free hyperparameters. The comparisons are descriptive without formal statistical tests. The hardware validation used a single backend, one execution per configuration, no error mitigation, so its errors carry sampling uncertainty. Signal-dependent sensing was implemented as classically specified gates, so an actual physical sensing with its own noise is not implemented and that may lead to even more degradation of performance.
\section{Conclusion}
The robustness of Quantum Computational-Sensing Advantage (QCSA) under noise using small scale (single- and two-qubit) QCS classifiers at a fixed sensing-resource budget is investigated. Through systematic noise insertion in simulations and further executions on IBM Quantum hardware, we observed that the lowest classification errors remain below the conventional-QS references at the same sensing-resource budget for the investigated tasks. Although limited in scope, these results provide encouraging evidence that QCSA can persist under noise. Further, we studied the importance of balancing circuit depth against accumulated noise. While deeper circuits perform better under ideal evolution, shallower allocations can become preferable as noise increases. Noise-aware training can recover a part of the resulting performance loss, although training instability in general parameterized QNN architectures remains a major challenge still. These findings motivate further investigation of QCSA in experimentally realizable sensing systems.
In particular, future work could consider sensing systems like nitrogen-vacancy (NV) centers in diamond, where magnetic fields can be encoded through spin-dependent phase accumulation and interleaved with coherent microwave control operations~\cite{degen2017,schirhagl2014}. Task-specific protocols could be developed for detecting magnetic-field thresholds, distinguishing oscillating-field frequencies, or identifying temporal signal patterns in presence of realistic sensor decoherence, imperfect control, and measurement noise, while comparing QCS against conventional sensing strategies under matched physical resource constraints.

\appendix
\section{Selected hyperparameters}
\label{app:hparams}
\begin{table}[!htbp]
 \centering
 \caption{Selected training hyperparameters (Adam, 250 epochs) for each allocation $(L,S)$ using grid search.}
 \label{tab:hparams}
 \begin{tabular}{lccc}
 \toprule
 System & $(L,S)$ & Learning rate & Batch size \\
 \midrule
 1Q & $(8,8)$ & $0.0075$ & 512 \\
 1Q & $(16,4)$ & $0.01$ & 256 \\
 1Q & $(32,2)$ & $0.01$ & 256 \\
 1Q & $(64,1)$ & $0.005$ & 256 \\
 \midrule
 2Q & $(1,64)$ & $0.015$ & 8192 \\
 2Q & $(4,16)$ & $0.01$ & 8192 \\
 2Q & $(8,8)$ & $0.01$ & 2048 \\
 2Q & $(16,4)$ & $0.01$ & 8192 \\
 2Q & $(32,2)$ & $0.01$ & 8192 \\
 2Q & $(64,1)$ & $0.01$ & 8192 \\
 \bottomrule
 \end{tabular}
\end{table}
\end{document}